\documentclass[amsmath,amssymb,amsfonts,aps,pre,preprint,superscriptaddress,bibnotes,showpacs,showkeys,longbibliography]{revtex4-2}
\usepackage{epsfig} 
\usepackage[english]{babel}

\usepackage[utf8]{inputenc}
\usepackage[T1]{fontenc}
\usepackage{lmodern}
\usepackage{graphicx}
\usepackage{hyperref}
\usepackage{xcolor}
\usepackage{subcaption}
\graphicspath{{Figures/}}
\usepackage{color}

\usepackage[normalem]{ulem}

\begin{document}
\title{Accommodation versus mediation between groups in social networks: a ``sociowetting'' transition}

\author{Joseph O. Indekeu}
\affiliation{Institute for  Theoretical Physics, KU Leuven, B-3001 Leuven, Belgium}

\author{Arkadiusz J\k{e}drzejewski}
\affiliation{Department of Computational Social Science, Wroc\l{}aw University of Science and Technology, 50-370 Wroc\l{}aw, Poland}

\author{Wim Verbruggen}
\affiliation{Center for Volatile Interactions, Department of Biology, University of Copenhagen, 2100 Copenhagen, Denmark}

\date{\today}

\begin{abstract}
A primitive network model is proposed in which groups that are socially connected, are described using the concepts of phases and interfaces in condensed matter physics. Groups are analogous to fluids held together by cohesive intragroup links, and adhesive intergroup links constitute their mutual interfaces. The only control variables of the model are the External-Internal ($EI$) indices of the groups, which interpolate between homophily and heterophily. A linear combination of the $EI$ indices of two groups is analogous to the interfacial tension between two fluids. For three interacting groups $A$, $B$ and $C$, social {\em accommodation} is analogous to a ``nonwet'' state in which three fluids are in pairwise contact at their mutual $A-B$, $B-C$ and $A-C$ interfaces. In contrast, social {\em mediation} corresponds to a ``wet'' state in which one fluid, say $C$, intrudes between $A$ and $B$. Using the condensed matter analogy, a phase transition of interface type, known as ``wetting transition'', is identified, in which the social dynamics suddenly changes from accommodation to mediation, when the $EI$ indices are varied. A ``wetting'' phase diagram is calculated to illustrate this scenario.
\end{abstract}

\maketitle

\section{Introduction}
Physics and network science have enjoyed an intense symbiosis in recent decades \cite{Alb:Bar:02,Blo:etal:12}. Various models in statistical and condensed matter physics have interesting solutions when implemented on random networks \cite{Dor:Gol:Men:08}. 
Conversely, the behavior of various real-world networks has become better understood and more predictable by virtue of the statistical physics methods that have been used to describe and analyze them. This is true in particular in the context of social dynamics \cite {Cas:For:Lor:09,Sir:etal:17,Sta:etal:26}. In this Letter, we pose and answer the following questions. Do the physical phenomena of cohesion, adhesion and wetting have counterparts in random networks relevant to social interactions, and, if so, what are the control variables? Conversely, when the level of adherence to, or detachment from a group entails qualitatively different social configurations, can their distinction be made quantitative using concepts and methods of statistical physics? 

We suggest that in networks with three groups, two distinct states of social dynamics can be identified solely by counting the intragroup and intergroup links. A suitable control variable is the External-Internal ($EI$) index of a group \cite{Kra:Ste:88}. For three interacting groups $A$, $B$ and $C$, the $EI$ index of group $A$ is the ratio of the number of intergroup links ($AB$ and $AC$) minus the  number of intragroup  links ($AA$), to the total number of links in which  nodes of group $A$ participate. The $EI$ index interpolates linearly between extreme homophily ($EI=-1$) and extreme heterophily ($EI=1$). Our aim is to show, employing an analogy with condensed matter physics, that the $EI$ indices can be tuned to make a transition between a state of social accommodation \cite{Par:Bur:21} and a state of social mediation \cite{Bus:Fol:05}. This transition is akin to an interfacial phase transition of ``wetting'' type \cite{Bonn:etal:09} in a fluid three-phase equilibrium. In the analogy, the ``nonwet'' state in physics represents a state of {\em accommodation} in sociology. For example, the three groups are on mutual speaking terms and ``agree'' or ``agree to disagree''. In contrast, the ``wet'' state represents a state of {\em mediation}. Two groups have very few intergroup links and a third group develops many connections with either one of the former two (for example, for mitigating a conflict, or, on the contrary, escalating it). The distinction between ``nonwet'' and ``wet'' states will be elaborated further in what follows.

\section{The model, interfaces and wetting}
We envisage a network in which three groups, $A$, $B$ and $C$, form through stochastic attachment of newly arriving members to already present ones, with probabilities 
\begin{equation}
\label{prob}
    0 \leq p_{IJ} \leq 1,
\end{equation}
for connecting a member (a ``node'') of group $I$ to a member of group $J$, with $I,J \in \{A,B,C\}$. It is assumed that a connection represents two individuals who know each other, regardless of whether they have aligned or opposing opinions. The nodes do not possess internal degrees of freedom and there are no ``signs'' on the links to distinguish friends from enemies. This sets this primitive model of social dynamics fundamentally apart from models of opinion dynamics (see, for a recent example, \cite{Thu:Hof:Kor:25}, and for a recent review, \cite{Sta:etal:26}). Furthermore, our analysis is of ``mean-field'' type in that only the average numbers of intra- and intergroup links are taken into account; all other elements of network structure are ignored.

The nine probabilities $p_{IJ}$ are not independent but satisfy three normalization constraints,
\begin{equation}
    \label{norm}
\sum_{J \in \{A,B,C\}} p_{IJ} = 1, \,\mbox{for} \;I \in \{A,B,C\}.
\end{equation}
The $p_{IJ}$ constitute the External-Internal ($EI$) indices of the groups. For a group $J$ in a network with three groups $J$, $K$ and $L$, we denote this index by $EI^{(3)}_{J|KL}$ and using \eqref{norm} we obtain, in a ``mean-field'' approximation in which actual fractions of links are replaced by their probabilities,
\begin{equation}
\label{EIversusp}
    -1 \leq EI^{(3)}_{J|KL} = p_{JK} + p_{JL} - p_{JJ} = 1 - 2 p_{JJ} \leq 1.
\end{equation} 
Negative values of $EI$ represent homophilic bias and positive values heterophilic bias in the attachment of nodes. Note that when there is ``no preference'' (meaning random attachment with $p_{JJ}=p_{JK}=p_{JL} = 1/3$), then the $EI$ index takes the value 1/3. More generally, for $N$ groups, ``no preference'' corresponds to $EI = (N-2)/N$, which is positive for all $N > 2$, and is interpreted as heterophilic bias in sociology and social network analysis.  

In a first step in the condensed matter physics analogy, we view the groups as liquid-like phases held together by cohesive intragroup links, and interpret the intergroup links as adhesive contacts that compose their mutual interfaces. An intragroup link $JJ$ is considered to lower the energy in bulk phase $J$, increasing its stability, and an intergroup link $IJ$ lowers the interfacial tension $\sigma_{IJ} (=  \sigma_{JI})$ between phases $I$ and $J$ \cite{Row:Wid:82}. High $\sigma$  corresponds to strong segregation between phases, and low $\sigma$ to weak segregation. Negative $\sigma_{IJ}$ implies mixing, causing the groups $I$ and $J$ to be no longer distinct \cite{Israelachvili,Row:Wid:82}. Consequently,  $\sigma > 0$ is a necessary requirement for interacting groups to be distinct.

The next step in the analogy is to relate the interfacial tension to the $EI$ indices. In order for the interface to be stable, the intergroup links must not overwhelm the intragroup links, otherwise the phases lose their cohesion and a single mixed phase results. It is therefore expedient to ensure $\sigma >0$ for abundant intragroup links and $\sigma <0$ for abundant intergroup links, with $\sigma = 0$ the lowest possible value for a well-defined (stable) interface.  These considerations lead us to adopt the following definition of a reduced (dimensionless) {\em interfacial tension} between groups $I$ and $J$,
\begin{equation}
    \label{sigmagen}
    \sigma_{IJ} \equiv p_{II} + p_{JJ} - p_{IJ} - p_{JI}, 
\end{equation}
and we require $\sigma_{IJ} > 0$ to ensure distinct social groups. 

Note that, in a network with only two groups, $I$ and $J$, the interfacial tension can be defined directly in terms of their $EI$ indices. In this setting, the $EI$ index of group $I$ is denoted by $EI^{(2)}_{I|J}$, and we define
\begin{equation}
    \label{sigmaversusEI}
    \sigma_{IJ} \equiv - \left(EI^{(2)}_{I|J} + EI^{(2)}_{J|I}\right), 
\end{equation}
which is identical to \eqref{sigmagen} when only two groups are present. Definition \eqref{sigmaversusEI} makes a correlation between negative $EI$ index (homophilic bias) and positive interfacial tension conspicuous.

To gain traction easily of the key concepts and results, we reduce the number of independent variables $p_{IJ}$ from six to three, by assuming reciprocity,
\begin{equation}
    \label{dyadic}
    p_{IJ} = p_{JI},
\end{equation}
signifying that the probability for a newly added member of $I$ to attach to an already present member of $J$ is symmetric in $I$ and $J$.

We now ask how we can quantify a configurational change analogous to ``wetting'' in the social network model, from a state of accommodation with pairwise intergroup connections to a state of mediation, in which direct connections between two groups $I$ and $J$ are lost at the convenience of the third group $K$, which gets prominently connected with groups $I$ and $J$. The role of the ``intermediary'' group $K$ can range from mitigator to escalator in a possible conflict between groups $I$ and $J$. 

To this end, we take a further step in the analogy with condensed matter physics. We distinguish ``wet'' and ``nonwet'' states and to invoke the possibility of a ``wetting'' phase transition \cite{MoldoverCahn,Bonn:etal:09}. In fluid three-phase equilibria, a ``nonwet'' state is the configuration in which the three fluid phases are in pairwise contact along their mutual interfaces. The interfaces meet in a tri-star configuration at a common line of contact \cite{Row:Wid:82}. In order for this ``nonwet'' state to be stable the interfacial tensions must satisfy the following three ``triangle inequalities'', which express the mechanical balance of forces acting on the contact line, 
\begin{equation}
    \label{Neumann}
    \sigma_{IJ} < \sigma_{IK} + \sigma_{KJ}\,\;\mbox{for} \;I \in \{A,B,C\} \; \mbox{and} \;  I \neq J \neq K \neq I.
\end{equation}
In a ``nonwet'' state, the three interfacial tensions can be represented as the sides of the ``Neumann triangle'' \cite{Row:Wid:82}.

A ``wet'' state can arise from a ``nonwet'' state when the Neumann triangle collapses to a line, and one of the aforementioned inequalities becomes an equality, as, for example, 
\begin{equation}
    \label{wet}
    \sigma_{AC} = \sigma_{AB} + \sigma_{BC},
\end{equation}
in which case phase $B$ ``wets'' the interface between phases $A$ and $C$. This corresponds to an {\em interfacial phase transition} in which a ``wetting layer'' of $B$ intrudes between $A$ and $C$. There is then  no longer a line of three-phase contact. The $A-C$ interface is dissolved by the interposition of phase $B$, between newly formed $A-B$ and $B-C$ interfaces. The transition between the ``nonwet'' and the ``wet'' state is a sharp phase transition in condensed matter physics, studied experimentally and theoretically in various systems \cite{Bonn:etal:09}.

\begin{figure}[h!]
    \centering
    \begin{subfigure}{0.32\linewidth}
        \label{fig:NonWet}
    \end{subfigure}
    \begin{subfigure}{0.33\linewidth}
       \label{fig:Wet}
    \end{subfigure}
    \includegraphics[width=\linewidth]{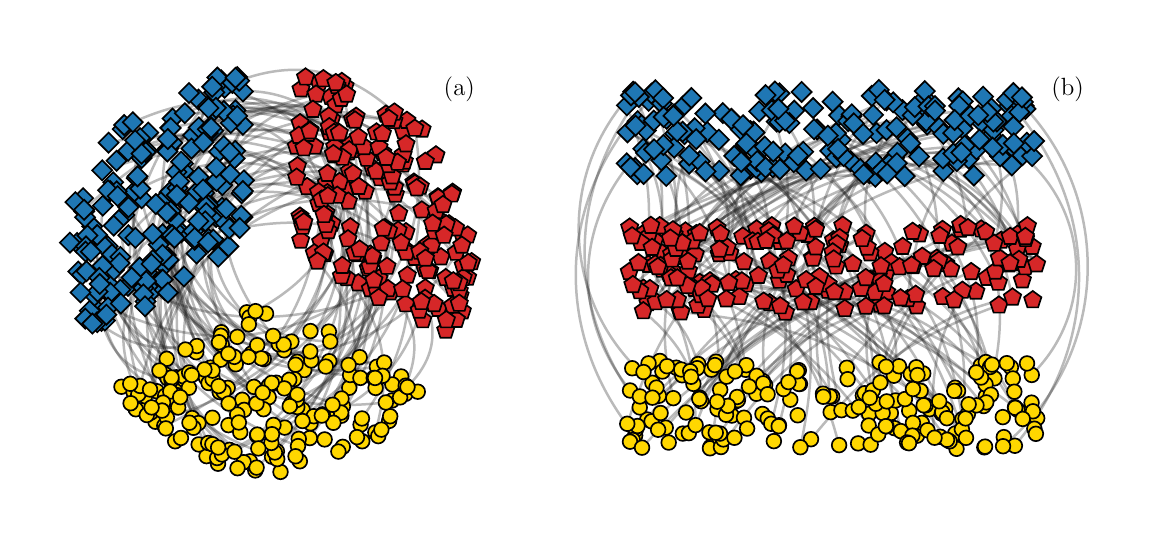}
        \caption{\label{fig:Wetting} Condensed matter physics analogy in which different states of social interaction in a network with three groups are represented as different interfacial configurations of three phase-segregated liquids in real space. The nodes of group $A$ (blue squares), group $B$ (red pentagons)  and group $C$ (yellow circles) are shown, together with the intergroup links. Intragroup links are not shown. (a) ``Nonwet'' state: accommodation.  Direct links between different groups are abundant and all three groups are in mutual social contact. They are distinct and ``coexist'' on friendly or not so friendly terms. (b) ``Wet'' state: mediation. Almost no direct social connections between groups $A$ and $C$ occur and nearly all paths from $A$ to $C$ pass through group $B$, which plays an intermediary role, for example, in a possible conflict between $A$ and $C$. Group $B$ is analogous to a liquid phase that wets the interface between liquid phases $A$ and $C$.}
    \end{figure}

``Nonwet'' and ``wet'' states of the social network are illustrated in Fig.~\ref{fig:Wetting} as liquid droplets in fluid three-phase equilibria. A network with three groups of nodes is generated using fixed attachment probabilities $p_{IJ}$. The nodes are analogous to molecules. The intragroup links (cohesive bonds between molecules of the same liquid) are not shown. The intergroup links (adhesive bonds between molecules in different phases) constitute the interfaces. For simplicity, translational invariance is assumed in the direction perpendicular to the picture. Fig. 1 (a) depicts a ``nonwet'' state in which the three liquids and their mutual interfaces meet around a core (the contact line) and the three dihedral angles $\theta_I$ subtended by the liquid phases satisfy $0 < \theta_I  \leq \pi$ (their sum being $2\pi$). This state represents social accommodation between each pair of groups. Fig.1 (b) features a ``wet'' state in which one liquid (with dihedral angle zero) intrudes between the other two (with dihedral angles $\pi$). In this state one group socially mediates between the other two. The possibility of a sharp transition between accommodation and mediation is the subject of the next section.

\section{``Wetting'' phase diagram }
The final step in the analogy is to derive the ``wetting'' phase diagram in the space of the $EI$-indices of the groups and to predict in which windows of indices accommodation or mediation prevails. We do this for the illustrative case that two groups, say $A$ and $C$, have the same $EI$-indices (matched homo- or heterophily bias), i.e., $EI^{(3)}_{A|BC} = EI^{(3)}_{C|AB}$. 

It is instructive to present the ``wetting'' phase diagram in the variables $EI^{(3)}_{A|BC}$ and $EI^{(3)}_{B|AC}$, which are related to $p_{AA}$ and $p_{BB}$ through \eqref{EIversusp}. With $p_{AA} = p_{CC}$, the normalizations \eqref{prob} and \eqref{norm} imply 
\begin{eqnarray}
\label{pab}
0 \leq p_{AB} &=& p_{BC}    =   (1 -  p_{BB}) / 2 \leq 1.\\
\label{pac}
0 \leq p_{AC} &=& (1 +  p_{BB}) / 2 - p_{AA} \leq 1.
\end{eqnarray}
Next, to ensure that the groups $A$, $B$ and $C$ are distinct, all three interfacial tensions must be positive. This provides the following inequalities,
\begin{eqnarray}
\sigma_{AB} &= &\sigma_{BC} = p_{AA} + 2 p_{BB}  -1 > 0.\\
\sigma_{AC} &=& 4 p_{AA} -  p_{BB} - 1 > 0.
\end{eqnarray}
Finally, the three triangle inequalities \eqref{Neumann} for a ``nonwet'' state must be verified. Since $\sigma_{AB} = \sigma_{BC}$, they reduce to
\begin{eqnarray}
\label{case1nonwet}
\sigma_{AC} &<& 2  \sigma_{AB}.\\
\sigma_{AC} &>& 0.
\end{eqnarray}
Only the first of these is informative since the second must always be satisfied. When \eqref{case1nonwet} holds, and all other hitherto derived inequalities are satisfied, a ``nonwet'' state (social accommodation) results in which the three groups are pairwise connected. However, when the inequality in \eqref{case1nonwet} is reversed, and all other hitherto derived inequalities are satisfied, a direct $AC$ contact is too costly in interfacial tension and  is replaced by the combination of an $AB$ and a $BC$ contact. This is the ``wet'' state (social mediation), in which groups $A$ and $C$ are disconnected, and ``wetting'' group $B$ acts as intermediary. On a technical note, in this case (of matched bias of groups $A$ and $C$) only ``wetting'' by $B$ is an option, since the Neumann triangle is isosceles.

\begin{figure}[h]
    \centering
            \includegraphics[width=0.7\linewidth]{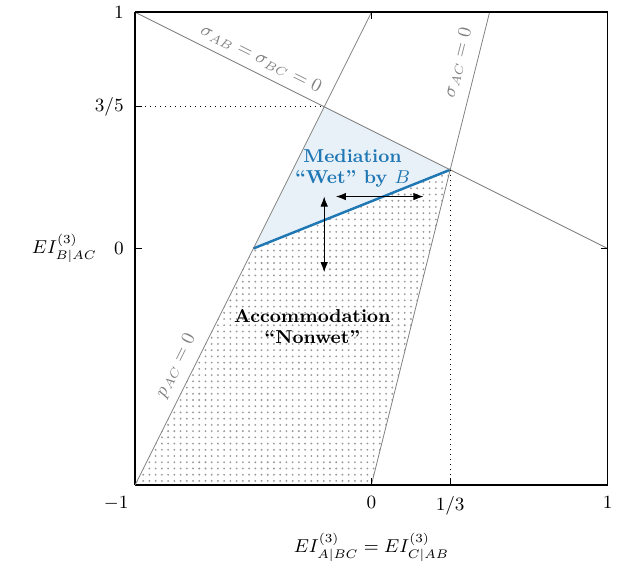}
            \caption{\label{fig:phasediagram} ``Sociowetting'' phase diagram in the space of $EI$ indices $EI^{(3)}_{A|BC} = EI^{(3)}_{C|AB}$ and $EI^{(3)}_{B|AC}$ of interacting groups $A$, $B$ and $C$ for the case that $A$ and $C$ have matched homo- or heterophily bias. The admissible sector (satisfying all constraints) is bounded by the lines $p_{AC}=0$,   $\sigma_{AB} = \sigma_{BC}=0$ and $\sigma_{AC}=0$. Within this sector, the domain of mutual connection of the three groups is the ``Nonwet'' state of social accommodation (dotted area) and the domain of social disconnection between $A$ and $C$, bridged by $B$, is the ``Wet by $B$'' state of social mediation (darker area). The ``wetting'' phase boundary (blue solid line) separates the ``wet'' and ``nonwet'' states. Paths entailing a sudden change of social dynamics, analogous to ``wetting'' phase transitions in condensed matter, are indicated by the arrows.}
    \end{figure}

Figure~\ref{fig:phasediagram} displays the ``sociowetting'' phase diagram for the symmetric case $EI^{(3)}_{A|BC} = EI^{(3)}_{C|AB}$. The interpretation of the phase diagram involves the following steps. The first important observation is that in order for connections between $A$ and $C$ to exist (i.e., $p_{AC} >0$), the necessary condition is $EI^{(3)}_{A|BC} = EI^{(3)}_{C|AB} > \left(-1 + EI^{(3)}_{B|AC}\right)/2$, which follows from \eqref{pac} and imposes a limit on possible homophilic bias of $A$ and $C$. Next, in order for the groups $A$, $B$ and $C$ to be distinct, a necessary condition is $EI^{(3)}_{A|BC} = EI^{(3)}_{C|AB} < 1/3$ and $EI^{(3)}_{B|AC} < 3/5$ (since all three interfacial tensions must be positive and $p_{AC}$ must be positive). This puts limits on the level of possible heterophilic bias for a group to remain cohesive, whereas homophilic bias is a stabilizing factor for a group. The final important point to note is that in the remaining admissible sector of the phase diagram we distinguish a large ``nonwet'' domain and a small ``wet by $B$'' domain of, respectively, accommodation and mediation.  

Within the admissible sector, it is conspicuous that no mediation  between $A$ and $C$ comes about if the candidate intermediary group $B$ has homophilic bias. In other words, in this model $A$ and $C$ stay well connected provided $B$ does not interfere much with $A$ and $C$. However, for a given fixed value of $EI^{(3)}_{A|BC} = EI^{(3)}_{C|AB}$, if group $B$ develops heterophilic bias and the increase in its $EI$ index causes the ``wetting'' phase boundary to be traversed, $B$ mediates between $A$ and $C$ (vertical up-arrow in Fig.~\ref{fig:phasediagram}). Conversely, when $B$ mediates between poorly interconnected groups $A$ and $C$, but reduces its heterophilic bias $EI^{(3)}_{B|AC}$, causing the ``wetting'' phase boundary to be traversed in the opposite direction (vertical down-arrow in Fig.~\ref{fig:phasediagram}), a transition from mediation to accommodation takes place. 

Also, groups $A$ and $C$ have the capacity to enter or leave their state of mediation (by $B$), even when the $EI$ index of $B$ is fixed (to a heterophilic value). This is shown by the horizontal arrows in Fig.~\ref{fig:phasediagram}. From a  state of accommodation (``nonwet'' state), $A$ and $C$ will typically get into a state of mediation (by $B$) by tending towards homophilic bias (horizontal arrow to the left in Fig.~\ref{fig:phasediagram}). This might have been expected, but the interesting result here is that this happens only when $B$ features heterophilic bias. Otherwise, the state of accommodation persists when $A$ and $C$ develop homophilic bias. This  emphasizes the possibly veiled role that the intermediary group $B$ can play. Finally, $A$ and $C$ can get out of, or resolve, a state of mediation (by $B$) by increasing their $EI$ indices (horizontal arrow to the right in Fig.~\ref{fig:phasediagram}).

A final result of this case study is that the ``wetting'' phase boundary in Fig.~\ref{fig:phasediagram} is inclined. This signifies that the fastest way to enter a state of accommodation is to increase the $EI$ indices of groups $A$ and $C$ and simultaneously to decrease the $EI$ index of group $B$. This might have been expected, because a decrease of the heterophilic bias of $B$ combined with an increased tendency towards heterophily of $A$ and $C$ must promote connections between $A$ and $C$.

We conclude as follows. In this Letter, we have shown that in the space of the $EI$ indices of socially interacting groups in a network model, a phase diagram can be obtained featuring a sharp boundary between 
a state of accommodation and a state of mediation. This finding emerged by virtue of an analogy between the multi-group social network and a phase-segregated mixture of fluids in condensed matter physics. In particular, a linear combination of $EI$ indices of groups corresponds to the interfacial tension between segregated fluid phases. A ``wetting transition'' takes place in which three groups that are pairwise mutually well connected (``nonwet'' state; social accommodation) suddenly transition to a state in which two groups mutually disconnect but both get well connected to a third group (``wet'' state; social mediation). The ``wetting'' phase boundary between ``wet'' and ``nonwet'' states corresponds to a quantitative relationship among the $EI$ indices of the three groups. It is illustrated how a sole change in the homo- or heterophily bias of groups can result in a sharp transition from accommodation to mediation and vice versa. 

\section*{Acknowledgements}
A different, but related model was the subject of the Master thesis of W.V., supervised by J.I. \cite{Ver:10}.
J.I. is grateful to the Wroc\l{}aw hub of Academia Europaea for supporting visits to Wroc\l{}aw University of Science and Technology and to Katarzyna Sznajd-Weron for discussions. A.J. acknowledges funding from the National Science Centre, Poland under the OPUS call in the Weave programme, project no. 2023/51/I/HS6/02269. W.V. is supported by the Villum Young Investigator grant (No. VIL53048) and Danmarks Frie Forskningsfond Forskningsprojekt 1 (No. 4314-00028B). The Danish National Research Foundation supported activities within the Center for Volatile Interactions (VOLT, DNRF168).
\bibliography{literature}

\end{document}